\documentclass[prx,aps,showpacs,twocolumn, preprintnumbers,
amsmath,amssymb,superscriptaddress,nofootinbib,longbibliography,nofootinbibjustification=justified,singlelinecheck=false]{revtex4-2}

\usepackage{physics}
\usepackage{braket}
\usepackage{bm}
\usepackage{graphicx}
\usepackage{booktabs}
\usepackage{lipsum}
\usepackage{hyperref} 
\usepackage{cleveref}
\usepackage{listings}
\usepackage{color}
\usepackage[x11names,svgnames]{xcolor}
\hypersetup{
    hidelinks,
    colorlinks=true,
    breaklinks=true,
    citecolor=SteelBlue,
    filecolor=LimeGreen,
    linkcolor=MediumBlue,
    urlcolor=MediumPurple
}

\providecommand{\sech}{\operatorname{sech}}
\providecommand{\arctanh}{\operatorname{arctanh}}
\newcommand{\rec}{\mathbf n}

\newcommand{\affFeyer}{Feyer, T\"ubingen, Germany}
\newcommand{\tuebingen}{Machine Learning in Science Cluster, Department of Computer Science, Faculty of Science, University of Tübingen, Tübingen, Germany}
\newcommand{\jena}{Institut für Festkörpertheorie und Optik, Friedrich-Schiller-Universität Jena, Jena, Germany}

\begin{document}
 
\title{Automated discovery of quantum-enhanced telescopes}

\author{Sören Arlt}
\email{soeren@feyer.ai}
\affiliation{\affFeyer}

\author{Mario Krenn}
\email{mario.krenn@uni-tuebingen.de}
\affiliation{\tuebingen}
\affiliation{\affFeyer}

\author{Xuemei Gu}
\email{xuemei.gu@feyer.ai}
\affiliation{\affFeyer}
\affiliation{\jena}

\begin{abstract}

Long-baseline interferometry collects light from spatially separated telescopes to achieve higher resolution than possible with a single telescope. At optical wavelengths, however, transmission losses limit the practical extension of interferometric baselines. Quantum-assisted protocols address this limitation by distributing entanglement between telescopes and estimating the relative phase of the collected stellar light through local measurements. When two telescopes share a single path-entangled auxiliary photon, passive local measurements can access at most half of the available phase information. Here, we use automated experiment design to discover a setup in which local squeezing makes previously discarded detection events useful. We find this scheme achieves 72.1\% of the available phase information per received stellar photon, exceeding the passive-measurement limit of 50\% without increasing the amount of distributed quantum resources. Our results also illustrate how automated experiment design can lead to physically interpretable mechanisms for quantum-enhanced stellar interferometry.

\end{abstract}

\maketitle

\begin{figure*}[!t]
  \centering
  \includegraphics[width=0.9\textwidth]{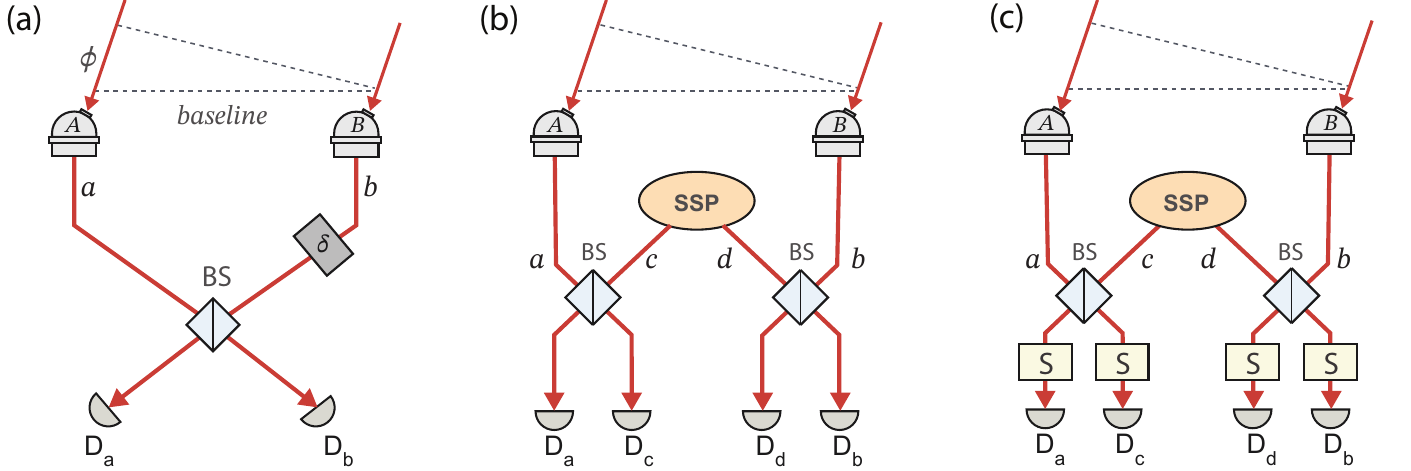}
  \caption{Optical long-baseline interferometry with two telescopes $A$ and $B$. (a)~Direct interferometry combines light collected at separated telescopes $A$ and $B$. (b)~The shared single photon scheme (SSP) scheme. A single photon is shared between auxiliary modes $c$ and $d$. At telescope $A$, stellar mode $a$ interferes with auxiliary mode $c$, while at telescope $B$, stellar mode $b$ interferes with auxiliary mode $d$. Both local measurements use balanced $50{:}50$ beam splitters (BSs) followed by photon-number-resolving detection. (c)~The automatically discovered scheme introduces a single-mode squeezer $S$ before each detector.}
  \label{fig:setup}
\end{figure*}

\textbf{\textit{Introduction.---}}The diffraction-limited angular resolution of a single optical telescope scales as the wavelength divided by the aperture diameter. Long-baseline interferometry improves resolution by coherently combining light from separated telescopes, replacing the aperture diameter with the projected baseline~\cite{monnier2003optical}. A well-known example is the Event Horizon Telescope, which formed an Earth-scale radio array and produced the first image of a black hole~\cite{eht2019first}. At radio wavelengths, each telescope can record the phase and amplitude of the incoming field for later combination, whereas optical interferometers typically require bringing the collected light together to interfere [Fig.~\ref{fig:setup}(a)]. Instruments such as CHARA~\cite{gies2024recent} and VLTI~\cite{merand2014vlti} have achieved baselines of up to a few hundred meters, enabling observations of stellar surfaces, binaries, and compact sources at the Galactic Center~\cite{roettenbacher2016no,lester2022visual,abuter2022deep}. Extending these baselines is challenging, as longer optical paths increase transmission loss and require increasingly precise phase stabilization and delay control.

Quantum-enabled interferometry addresses these difficulties using tools from quantum information science~\cite{huang2026quantum,tsang2019resolving}. Several approaches have been explored, including quantum repeaters, networks, and memories~\cite{gottesman2012longer,khabiboulline2019optical,khabiboulline2019quantum}, multiple auxiliary photons~\cite{marchese2023large,modak2025large}, error correction~\cite{huang2022imaging}, two-photon interferometry~\cite{stankus2022twophoton},
noiseless linear amplification~\cite{yang2015long}, optimized local circuits~\cite{czupryniak2023optimal}, continuous-variable teleportation~\cite{wang2025astronomical,huang2024limited}, optimal entanglement-assisted protocols~\cite{zhang2025criteria}, and spatial-mode demultiplexing~\cite{tsang2016quantum,tsang2019resolving}. Experimental progress has also been made in this direction~\cite{crawford2023towards,brown2023interferometric,stas2026entanglement,wang2026memory,zhang2026quantum,wu2026baseline}; for a recent overview, see Ref.~\cite{gozzard2026progress}.

A conceptually simple entanglement-assisted protocol uses a shared single photon (SSP) prepared in a coherent superposition of two spatial modes, one at each telescope~\cite{gottesman2012longer,marchese2023large}. At each telescope, the auxiliary mode interferes locally with the incoming starlight [Fig.~\ref{fig:setup}(b)]. In the weak-light regime, the stellar state is dominated by its vacuum and single-photon components, with the source position encoded in the relative phase of the latter. In this scheme, only events with one photon at each telescope yield phase-dependent detection probabilities, whereas those with both photons at the same telescope have phase-independent probabilities and are discarded. The phase-sensitive events account for half of all events conditioned on receiving one stellar photon, and the classical Fisher information (CFI) is $0.50$ per received stellar photon in the ideal setup~\cite{gottesman2012longer,marchese2023large}. While sharing additional auxiliary photons can increase the CFI~\cite{marchese2023large}, a natural question is whether the discarded events can be made informative by modifying local measurements without increasing shared entangled resources.

Here we show that this is possible with \emph{local squeezing}. Using automated discovery~\cite{krenn2016automated,krenn2020computer,ruiz2023digital,klimesch2026designing}, we identify a scheme in which a single-mode squeezer is placed before each photon-number-resolving detector [Fig.~\ref{fig:setup}(c)]. By changing photon number in pairs, squeezing allows the two alternatives in which both photons arrive at one telescope or the other to contribute to common detection outcomes and interfere. The CFI ideally reaches $0.721$ per received stellar photon at a squeezing strength of $r\simeq0.6585$ ($5.72$~dB)~\cite{note_squeezing_db}. Our results suggest that local active optics can offer new opportunities for information extraction in quantum-assisted stellar interferometry.

\textbf{\textit{Automated discovery.---}}The measurement scheme with local squeezing [Fig.~\ref{fig:setup}(c)] was identified using automated experimental design~\cite{krenn2016automated,krenn2020computer,ruiz2023digital,klimesch2026designing}. Instead of restricting the search to a specific measurement scheme, we start from a general parametrized optical ansatz with 44 tunable parameters (Fig.~\ref{fig:ansatz_setup} in the Appendix), comprising a shared-resource block with a single-photon source and a laser, and two local measurement blocks. We use our JAX-based quantum optics simulator \texttt{esQueranto}~\cite{armezzani2026esqueranto}, which employs
analytical expressions for squeezing operations to accelerate the simulation~\cite{gu2025analytical}, to maximize the CFI per received stellar photon via gradient-based optimization. We subsequently simplify the setup by iteratively removing optical elements and reoptimizing the remaining parameters while preserving the CFI. The search thus leads to the setup presented here, in which local squeezing is added to the SSP scheme [Fig.~\ref{fig:setup}(b)].
\begin{figure*}[t]
\centering
\includegraphics[width=\textwidth]{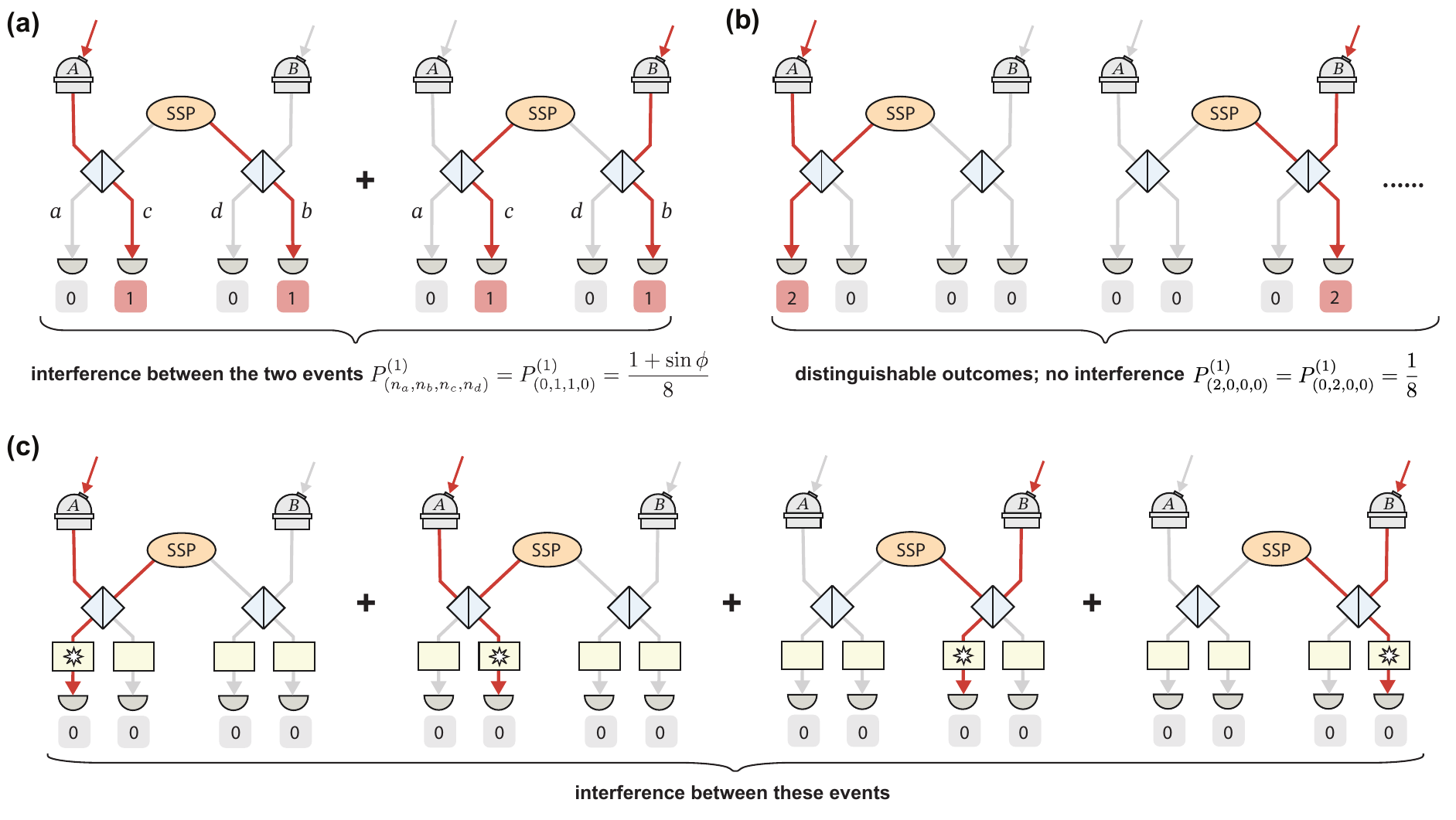}
\caption{Detection cases in the standard shared and squeezing-enhanced SSP schemes. Red highlights the optical paths involved in each detection process, while gray indicates the remaining paths. (a)~In the standard SSP scheme [Fig.~\ref{fig:setup}(b)], the detection outcome $(0,1,1,0)$ can arise from two indistinguishable alternatives whose amplitudes interfere, giving the phase-dependent probability $(1+\sin\phi)/8$. (b)~The bunched outcome $(2,0,0,0)$ identifies which telescope received both photons, preventing interference between the two arrival alternatives. Its probability is $1/8$, independent of $\phi$. (c)~In the automatically discovered scheme [Fig.~\ref{fig:setup}(c)], squeezing changes photon number in pairs, allowing the two arrival alternatives to contribute to common detection outcomes, such as $(0,0,0,0)$, and interfere. These probabilities become phase dependent.}
\label{fig:clickpatten}
\end{figure*}

\textbf{\textit{The SSP scheme.---}}To understand the role of local squeezing, we first analyze the SSP setup in Fig.~\ref{fig:setup}(b). In the weak-light regime typical of optical astronomy,
the stellar state is
$\rho_\star=(1-\epsilon)\rho_0+\epsilon\rho_1+O(\epsilon^2)$,
where $\epsilon\ll1$ is the mean stellar photon number per
temporal mode across both telescopes,
$\rho_0=\ket{00}_{ab}\bra{00}_{ab}$, and
$\rho_1=\ket{\psi_\star(\phi)}\bra{\psi_\star(\phi)}$.
For equal intensities and unit visibility, the stellar
and auxiliary single-photon states are
\begin{align}
\ket{\psi_\star(\phi)}
&=\frac{\ket{10}_{ab}+e^{i\phi}\ket{01}_{ab}}{\sqrt{2}},
\label{eq:star}\\
\ket{\psi_{\rm SSP}}
&=\frac{i\ket{10}_{cd}+\ket{01}_{cd}}{\sqrt{2}},
\label{eq:inputs}
\end{align}
where $\phi$ is the stellar phase difference and we assume the auxiliary
photon provides a shared phase reference~\cite{zhang2025criteria}.

We group the stellar and auxiliary modes by telescope, $A=(a,c)$ and
$B=(b,d)$, with local photon numbers $N_A=n_a+n_c$ and $N_B=n_b+n_d$. Conditioned on receiving one stellar photon, the joint input state is
$\ket{\Psi(\phi)}=\ket{\psi_\star(\phi)}\ket{\psi_{\rm SSP}}
=\ket{\Psi_{\rm o}}+\ket{\Psi_{\rm e}}$, where
\begin{align}
\ket{\Psi_{\rm o}}&=\frac12\underbrace{\big(
\ket{10}_A\ket{01}_B+i e^{i\phi}\ket{01}_A\ket{10}_B
\big)}_{(N_A,N_B)=(1,1)},\\
\ket{\Psi_{\rm e}}&=\frac12\big(
\underbrace{i\ket{11}_A\ket{00}_B}_{(N_A,N_B)=(2,0)}+
\underbrace{e^{i\phi}\ket{00}_A\ket{11}_B}_{(N_A,N_B)=(0,2)}
\big).
\end{align}
The subscripts $\mathrm{o}$ and $\mathrm{e}$ indicate that the photon numbers at the telescopes are
both odd or both even, respectively. In $\ket{\Psi_{\rm o}}$, each telescope receives one photon, whereas in $\ket{\Psi_{\rm e}}$, both photons arrive at the same telescope.

At each telescope, the stellar and auxiliary modes are mixed at a balanced $50{:}50$ beam splitter. For $\ket{\Psi_{\rm o}}$, the two alternatives, with the stellar photon at one telescope and the auxiliary photon at the other or vice versa, can lead to the same detection outcome and interfere [Fig.~\ref{fig:clickpatten}(a)]. The detection probabilities $P^{(1)}_{\mathbf n}$, conditioned on one received stellar photon, are given for $\mathbf n=(n_a,n_b,n_c,n_d)$ by
\begin{equation}
P^{(1)}_{(1,1,0,0)}=\frac{1-\sin\phi}{8},\quad
P^{(1)}_{(1,0,0,1)}=\frac{1+\sin\phi}{8},
\label{eq:passive_prob}
\end{equation}
with $P^{(1)}_{(0,0,1,1)}=P^{(1)}_{(1,1,0,0)}$ and $P^{(1)}_{(0,1,1,0)}=P^{(1)}_{(1,0,0,1)}$. For $\ket{\Psi_{\rm e}}$, both photons arrive at the same telescope and bunch into either output port via Hong--Ou--Mandel interference~\cite{hong1987measurement}. The output state is
\begin{align}
\ket{\psi_{\rm e}}
=-\frac{1}{2\sqrt{2}}\Big[
&(\ket{20}_A+\ket{02}_A)\ket{00}_B \nonumber\\
&-ie^{i\phi}\ket{00}_A(\ket{20}_B+\ket{02}_B)
\Big].
\label{eq:same}
\end{align}
Each outcome identifies which telescope received both photons, preventing interference between the two arrival alternatives. The four bunched outcomes thus have phase-independent probabilities of $1/8$ [Fig.~\ref{fig:clickpatten}(b)].

To quantify the accessible phase information, we evaluate the CFI using the detection probabilities $P_{\mathbf n}=(1-\epsilon)P^{(0)}_{\mathbf n}+\epsilon P^{(1)}_{\mathbf n}$, where $P^{(0)}_{\mathbf n}$ and $P^{(1)}_{\mathbf n}$ correspond to zero and one received stellar photon, respectively. In the ideal setup, zero and one received stellar photon lead to odd and even total photon counts, respectively. Since $P^{(0)}_{\mathbf n}$ is independent of $\phi$, the CFI reduces to
\begin{equation}
F_\phi=\sum_{\mathbf n}
\frac{(\partial_\phi P_{\mathbf n})^2}{P_{\mathbf n}}
=\epsilon\sum_{\mathbf n}
\frac{(\partial_\phi P^{(1)}_{\mathbf n})^2}{P^{(1)}_{\mathbf n}}
=\epsilon F_\phi^{(1)},
\label{eq:CFIfactor}
\end{equation}
where the sums exclude zero probabilities and $F_\phi^{(1)}$ is the CFI per received stellar photon. At $\phi=0$, the four phase-dependent outcomes each contribute $1/8$, yielding $F_\phi^{(1)}=1/2$ and $F_\phi=\epsilon/2$. Since the stellar single-photon state has unit quantum Fisher information (QFI), the SSP scheme extracts half of the available information.

This can also be understood from the symmetry of the passive measurement. Since the beam splitters conserve the total photon number at each telescope, the detection probabilities are invariant under independent local phase
rotations~\cite{bartlett2007reference,zhang2025criteria},
\begin{equation}
R(\theta_A,\theta_B)
=e^{i\theta_A\hat{N}_A}\otimes
e^{i\theta_B\hat{N}_B},
\label{eq:local_rotation}
\end{equation}
where $\hat{N}_A=\hat{n}_a+\hat{n}_c$ and $\hat{N}_B=\hat{n}_b+\hat{n}_d$ are the local photon-number operators. At each telescope, the stellar and auxiliary modes undergo the same phase rotation. Under this $U(1)_A\times U(1)_B$ symmetry, the allowed measurements cannot distinguish the joint state
$\rho=\ket{\Psi(\phi)}\bra{\Psi(\phi)}$ from any of its locally rotated states $R\rho R^\dagger$. Averaging over all rotation angles therefore leaves the measurement statistics unchanged, giving the equivalent state~\cite{bartlett2007reference,zhang2025criteria}
\begin{equation}
\bar{\rho}=\frac{1}{(2\pi)^2}
\int_0^{2\pi}\!\!\int_0^{2\pi}
R\rho R^\dagger\,d\theta_A\,d\theta_B.
\end{equation}
Both terms in $\ket{\Psi_{\rm o}}$ acquire the same phase factor $e^{i(\theta_A+\theta_B)}$, preserving their coherence. In $\ket{\Psi_{\rm e}}$, the coherence between the two terms acquires a factor $e^{2i(\theta_A-\theta_B)}$ and vanishes upon averaging. Only the odd component retains phase information. The CFI obtained above reaches the maximum of $1/2$ per received stellar photon allowed by this symmetry for the given SSP input~\cite{zhang2025criteria}.

\begin{figure}[!t]
\centering
\includegraphics[width=0.48\textwidth]{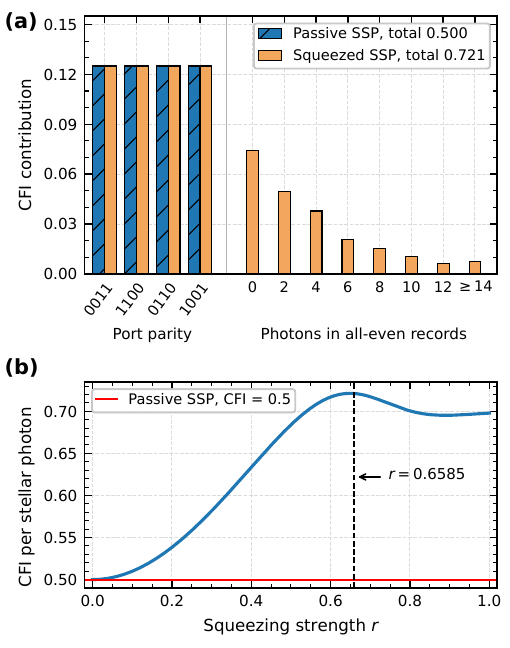}
\caption{Classical Fisher information (CFI) per received stellar photon at $\phi=0$ in the ideal case. (a)~CFI contributions from detection outcomes grouped by photon-number parity in each mode $(a,b,c,d)$, with 0 and 1 denoting even and odd photon numbers, respectively. For example, the parity group $1100$ includes $\ket{1100}$, $\ket{3100}$, $\ket{1300}$, and $\ket{1120}$. Outcomes with even photon numbers in all four modes are further grouped by their total detected photon number. (b)~CFI as a function of the squeezing strength $r$. The dashed line marks $r\simeq0.6585$ ($5.72$~dB), at which the CFI contribution from the vacuum outcome is maximal.}
\label{fig:results}
\end{figure}
\textbf{\textit{Squeezing-enhanced SSP scheme.---}}The two terms in $\ket{\Psi_{\rm e}}$ differ by two photons at each telescope but share the same local parity. The setup identified by our automated search [Fig.~\ref{fig:setup}(c)] exploits this property by placing a single-mode squeezer before each detector. The squeezing operator for mode $j$ is
\begin{equation}
S_j(r,\vartheta)
=\exp\!\left[\frac{r}{2}
\left(e^{-i\vartheta}a_j^2-
e^{i\vartheta}a_j^{\dagger 2}\right)\right],
\label{eq:Sj}
\end{equation}
where $a_j$ and $a_j^\dagger$ are the annihilation and creation operators, and $r$ and $\vartheta$ denote the squeezing strength and phase, respectively. We assume identical squeezers with phase-locked pumps and set $\vartheta=0$. The pumps provide an additional shared optical phase reference.

Single-mode squeezing preserves photon-number parity in each mode. In the ideal setup, zero and one received stellar photon thus still lead to odd and even total photon counts, respectively, so Eq.~\eqref{eq:CFIfactor} remains valid within the vacuum--one-photon approximation.

To illustrate how squeezing recovers phase information, we consider the vacuum outcome $(0,0,0,0)$. Each of the four bunched states in Eq.~\eqref{eq:same} can lead to this outcome through photon-pair annihilation. Since the vacuum does not reveal which telescope received both photons, the corresponding amplitudes interfere
[Fig.~\ref{fig:clickpatten}(c)]. The resulting probability is (see Appendix)
\begin{equation}
P^{(1)}_{(0,0,0,0)}(\phi)
=\frac{1+\sin\phi}{2}\tanh^2 r\,\mathrm{sech}^4 r.
\label{eq:P0000}
\end{equation}
At $\phi=0$, its contribution to $F_\phi^{(1)}$ is
\begin{equation}
F^{(1)}_{(0,0,0,0)}
=\frac12\tanh^2 r\,\mathrm{sech}^4 r,
\label{eq:F0000}
\end{equation}
which reaches its maximum at $\tanh^2 r=1/3$, corresponding to $5.72$~dB of squeezing ($r\simeq0.6585$).

The recovery of phase information can also be understood from the change in measurement symmetry. Unlike passive optics, squeezing changes photon number in pairs while preserving photon-number parity. Under the local phase rotations in Eq.~\eqref{eq:local_rotation}, the pair creation terms in Eq.~\eqref{eq:Sj} acquire phase factors $e^{2i\theta_A}$ and $e^{2i\theta_B}$ at telescopes $A$ and $B$, respectively, while the pair annihilation terms acquire the corresponding complex conjugates. For nonzero squeezing and fixed pump phases, the squeezing operators remain invariant only for $\theta_A,\theta_B\in\{0,\pi\}$ modulo $2\pi$. As shown in the Appendix, the local phase symmetry of the measurement thus reduces from $U(1)_A\times U(1)_B$ to $\mathbb{Z}_{2,A}\times\mathbb{Z}_{2,B}$. Averaging the input state over the local parity symmetry gives~\cite{bartlett2007reference}
\begin{align}
\bar{\rho}_{\rm par}
&=\frac14\sum_{\theta_A,\theta_B\in\{0,\pi\}}
R(\theta_A,\theta_B)\rho R^\dagger(\theta_A,\theta_B)
\nonumber\\
&=\ket{\Psi_{\rm o}}\bra{\Psi_{\rm o}}
+\ket{\Psi_{\rm e}}\bra{\Psi_{\rm e}}.
\label{eq:parity_average}
\end{align}
For each rotation in the sum, the phase factor $e^{2i(\theta_A-\theta_B)}$ is unity. The coherence between the two terms in $\ket{\Psi_{\rm e}}$ therefore survives the averaging and can contribute to the phase-dependent detection probabilities.

To quantify the CFI enhancement, we group the detection outcomes by their mode-wise parity patterns [Fig.~\ref{fig:results}(a)]. For example, squeezing can transform the coincidence component $\ket{1100}$
into a superposition including $\ket{3100}$, $\ket{1300}$, and $\ket{1120}$. Since the four coincidence components have distinct parity patterns, the relative probabilities within each group depend only on the squeezing parameters. Each group thus retains its original CFI contribution of $1/8$ at $\phi=0$, giving a combined contribution of $1/2$. 

In contrast, the four bunched components share the same parity pattern and can contribute coherently to common detection outcomes. At $r\simeq0.6585$, outcomes with even photon numbers in all four modes contribute an additional CFI of $0.221$, raising the total to $F_\phi^{(1)}\simeq0.721$ at $\phi=0$ [Fig.~\ref{fig:results}(b)]. With phase-locked pumps, the scheme thus extracts $72.1\%$ of the available information per received stellar photon, beating the $50\%$ limit of the SSP scheme without distributing more entanglement.

\textbf{\textit{Conclusion.---}}We used automated experiment design to discover a scheme that recovers phase information from bunched two-photon states in the SSP scheme by placing a single-mode squeezer before each detector. With $5.72$~dB of squeezing and phase-locked pumps, the CFI per received stellar photon increases from $0.50$ to $0.721$ at $\phi=0$ in the ideal lossless case. The pumps provide an additional shared phase reference, allowing local squeezing to reduce the measurement symmetry from $U(1)_A\times U(1)_B$ to $\mathbb{Z}_{2,A}\times\mathbb{Z}_{2,B}$ without requiring additional distributed entanglement. Related uses of squeezing before detection have been explored in optical Bell-state measurements ~\cite{zaidi2013beating,kilmer2019boosting,bianchi2025predetection} and photonic qudit fusion~\cite{laha2026squeezing}, where squeezing increases the success probability beyond that of the corresponding passive schemes.

While the parity structure enables the recovery of phase information, it also makes the squeezing scheme sensitive to photon loss. In particular, photon loss can change the detected photon-number parity, allowing the much more probable zero-stellar-photon contribution to contaminate phase-sensitive detection outcomes. Quantum error correction has been proposed to protect starlight against loss and noise~\cite{huang2022imaging,huang2026quantum}. It would be interesting to ask whether related ideas could preserve the parity structure exploited here. 

Beyond future efforts to improve robustness, the present findings motivate the exploration of more general measurement architectures through automated experiment design. Extending the optical ansatz to networks of multiple telescopes, multiphoton resources, and local multiport interferometers would considerably broaden the range of accessible experimental configurations~\cite{klimesch2026designing}. Generalized squeezing processes of order $k$~\cite{braunstein1987generalized,zelaya2018generalized, gordillo2026quantum} could, in principle, enable interference between components whose local photon numbers differ by multiples of $k$, although their experimental realization remains challenging. Incorporating realistic experimental imperfections and resource constraints directly into automated experiment design could reveal new measurement schemes for quantum-assisted stellar interferometry.



\textbf{\textit{Acknowledgments.---}} M.K. acknowledges support by the European Research Council (ERC) under the European Union's Horizon Europe research and innovation programme (ERC-2024-STG, 101165179, ArtDisQ) and from the German Research Foundation DFG (EXC 2064/1, Project 390727645). X.G. acknowledges support from the Alexander von Humboldt Foundation and the Deutsche Forschungsgemeinschaft (DFG, German Research Foundation) – Project-ID 398816777 – SFB 1375.

 
\bibliography{ref}
\clearpage
\newpage

\raggedbottom
\section*{Appendix}
\begin{figure*}[!t]
\centering
\includegraphics[width=0.95\linewidth]{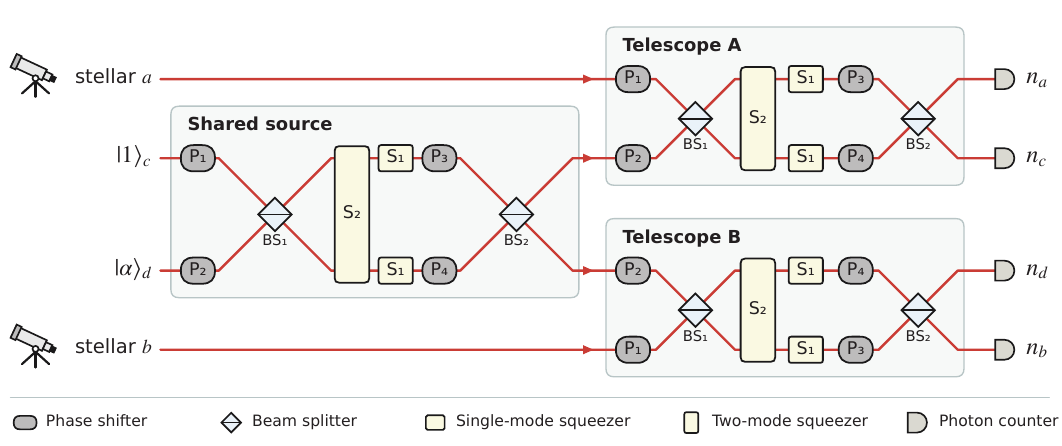}
\caption{Optical ansatz for two telescopes. Telescope $A$ receives modes $a,c$ and telescope $B$ receives modes $b,d$. The paths are drawn in the order $a,c,d,b$. We write the detection outcomes in the order $a,b,c,d$ throughout the text.}
\label{fig:ansatz_setup}
\end{figure*}
\subsection*{Optical ansatz and optimization}
\label{app:search}

\textit{Full optical ansatz.---}We show the optical ansatz in Fig.~\ref{fig:ansatz_setup}. It consists of a shared
source and two local measurement blocks, one at each telescope. The inputs to the shared source are a single
photon in mode $c$ and a coherent state $\ket{\alpha}_d$. Each block contains phase shifters, beam splitters, single-mode squeezers and a two-mode squeezer. We vary $\alpha$ and the optical parameters of the three blocks to maximize the CFI per received stellar photon, $F_\phi/\epsilon$.

We perform the optimization at $\phi=0$, $\epsilon=0.01$ and unit visibility. We use a cutoff of 15 for each mode. Summing over these outcomes without renormalizing, we obtain the retained probability $p_{\rm ret}$ and estimate the mean total photon number $\bar N$ across the four output modes,
\begin{align*}
p_{\rm ret}&=\sum_{\rec}P_{\rec},\;\bar N=\sum_{\rec}(n_a+n_b+n_c+n_d)P_{\rec}.
\end{align*}
The loss function is
\begin{align}
\mathcal L={}&-\frac{\widetilde F_\phi}{\epsilon}
+80\,g_{2000}(0.997-p_{\rm ret})\nonumber\\
&+3\,g_{250}(\bar N-N_{\max}),
\label{eq:objective}
\end{align}
where $\widetilde F_\phi$ is the numerical estimate of the CFI obtained from the retained outcomes and
$g_{\kappa}(z)=\ln(1+e^{\kappa z})/\kappa$ is a smooth approximation to $\max(0,z)$. The last two terms penalize a retained probability below $0.997$ and a mean total photon number above a chosen threshold $N_{\max}$, respectively. We vary $N_{\max}$ from $2$ to $7$ in steps of $0.5$ and minimize $\mathcal L$ using Adam from different random initializations for each value.

\textit{Simplification.---}For all values of $N_{\max}$ considered, the solutions of the full ansatz have a negligible coherent-state amplitude. We therefore set $\alpha=0$. We further simplify the optimized setup by iteratively removing optical elements and reoptimizing the remaining parameters while preserving the CFI quality.

This procedure reduces the shared source to a single beam splitter distributing the auxiliary photon between
the two telescopes. Each telescope retains $\mathrm{BS}_1$ and the two single-mode squeezers in Fig.~\ref{fig:ansatz_setup}. For this simplified setup, increasing $N_{\max}$ beyond $4$ yields no appreciable improvement in the optimized CFI.

The optimization gives nearly balanced beam splitters and nearly equal squeezing strengths. We therefore fix the beam splitters at $50{:}50$ and the squeezers at a common strength. For the symmetric setup in Fig.~\ref{fig:setup}(c), we choose $r\simeq0.6585$ to maximize the contribution of the vacuum outcome to the CFI at $\phi=0$.

\subsection*{Local phase symmetry and the QFI}
\label{app:bs}

\textit{Local optical transformations.---}In Fig.~\ref{fig:setup}(c), a balanced beam splitter mixes
the stellar and auxiliary modes at each telescope, followed by a single-mode squeezer in each output mode.
We denote the corresponding local optical transformations at telescopes $A$ and $B$ by
\begin{align}
U_A&=(S_a\otimes S_c)\mathcal B_A,\nonumber\\
U_B&=(S_b\otimes S_d)\mathcal B_B,
\label{eq:localU}
\end{align}
where $\mathcal B_A$ and $\mathcal B_B$ act on modes $(a,c)$ and $(b,d)$, respectively, and $S_j=S_j(r,0)$
is defined in Eq.~\eqref{eq:Sj}. For the passive setup in Fig.~\ref{fig:setup}(b), $r=0$, so that $U_A=\mathcal B_A$ and $U_B=\mathcal B_B$.

\textit{Photon-counting probabilities.---}Conditioned on receiving one stellar photon, the joint input state is
$\ket{\Psi(\phi)}=\ket{\psi_\star(\phi)}
\ket{\psi_{\rm SSP}}$. The state before detection is
\begin{equation}
\ket{\Psi_{\rm out}(\phi)}
=(U_A\otimes U_B)\ket{\Psi(\phi)}.
\label{eq:cfi_out}
\end{equation}
We record the photon counts in the order $\rec=(n_a,n_b,n_c,n_d)$. Grouping the modes by
telescope, we write
\[
\ket{\rec}=\ket{n_a,n_c}_A\otimes\ket{n_b,n_d}_B.
\]
For example, $\ket{1010}=\ket{11}_A\ket{00}_B$.

The probability amplitude $\mathcal A_{\rec}(\phi)$ for detecting the outcome $\rec$ is obtained by projecting the output state onto $\ket{\rec}$,
\begin{align}
\mathcal A_{\rec}(\phi)
&=\braket{\rec|\Psi_{\rm out}(\phi)}=\bra{\rec}(U_A\otimes U_B)\ket{\Psi(\phi)}.
\label{eq:cfi_projection}
\end{align}
The corresponding detection probability is
\begin{align*}
P^{(1)}_{\rec}(\phi)
&=|\mathcal A_{\rec}(\phi)|^2=\bra{\Psi_{\rm out}(\phi)}
\ket{\rec}\bra{\rec}
\ket{\Psi_{\rm out}(\phi)}.
\end{align*}
Since the photon counts are measured locally, the joint projector factorizes as
\begin{align*}
\ket{\rec}\bra{\rec}
&=\big(\ket{n_a,n_c}\bra{n_a,n_c}\big)_A\otimes
\big(\ket{n_b,n_d}\bra{n_b,n_d}\big)_B.
\end{align*}
Substituting Eq.~\eqref{eq:cfi_out}, we obtain
\begin{align}
P^{(1)}_{\rec}(\phi)
&=\bra{\Psi(\phi)}
E^A_{n_a n_c}\otimes E^B_{n_b n_d}
\ket{\Psi(\phi)},
\label{eq:joint_effect}
\end{align}
where
\begin{equation}
E^X_{uv}=U_X^\dagger\ket{u,v}\bra{u,v}U_X
\label{eq:local_effect}
\end{equation}
is the local measurement operator associated with detecting $u$ and $v$ photons in the two output modes at telescope $X\in\{A,B\}$.

\textit{Local phase rotations.---}A rotation $R_X(\theta_X)=e^{i\theta_X\hat N_X}$ of both input modes at $X$ multiplies $\ket{u,v}$ by $e^{i(u+v)\theta_X}$. Replacing $\ket{\chi}$ by $R_X\ket{\chi}$ replaces $E^X_{uv}$ in the expectation value by $R_X^\dagger E^X_{uv}R_X$. The measurement is invariant if
\begin{equation}
R_X^\dagger E^X_{uv}R_X=E^X_{uv}
\label{eq:invariance}
\end{equation}
for every outcome. The passive beam splitter conserves $\hat N_X$, and $\ket{u,v}\bra{u,v}$ commutes with $\hat N_X$. Equation~\eqref{eq:invariance} therefore holds for any angle at either telescope, giving $U(1)_A\times U(1)_B$.

Squeezing changes photon number in pairs, so $U_X$ still commutes with $R_X(\pi)=(-1)^{\hat N_X}$. To exclude other rotations, we test Eq.~\eqref{eq:invariance} for zero counts in both output modes. For this outcome $E^X_{00}=U_X^\dagger\ket{00}\bra{00}U_X$.

The balanced beam splitter leaves $\ket{00}$ unchanged and maps $\ket{11}$ to $i(\ket{20}+\ket{02})/\sqrt2$. Since the two single-mode squeezers act independently and
$\ket{nm}=\ket{n}\otimes\ket{m}$, we have
\begin{align*}
\bra{00}(S\otimes S)\ket{nm}
&=\bra{0}S\ket{n}\,\bra{0}S\ket{m}.
\end{align*}
Writing $s=\sech r$ and $t=\tanh r$, the single-mode amplitudes for $S=S(r,0)$ are
\begin{align*}
\bra{0}S\ket{0}&=\sqrt{s},\; \bra{0}S\ket{2}=\frac{\sqrt{s}\,t}{\sqrt2},
\end{align*}
as derived below in Eq.~\eqref{eq:coeff}.

We can now calculate the amplitudes for detecting zero photons in both output modes. For the two input
states $\ket{00}$ and $\ket{11}$, respectively, we obtain
\begin{align}
\bra{00}U_X\ket{00}
&=\bra{00}(S\otimes S)\ket{00}\nonumber\\
&=\bra{0}S\ket{0}\,\bra{0}S\ket{0}\nonumber\\
&=\sqrt{s}\sqrt{s}=s,\nonumber\\[4pt]
\bra{00}U_X\ket{11}
&=\frac{i}{\sqrt2}\bra{00}(S\otimes S)
\big(\ket{20}+\ket{02}\big)\nonumber\\
&=\frac{i}{\sqrt2}\Big[
\bra{0}S\ket{2}\,\bra{0}S\ket{0}\nonumber\\
&\qquad+\bra{0}S\ket{0}\,\bra{0}S\ket{2}\Big]
\nonumber\\
&=\frac{i}{\sqrt2}\left(
\frac{st}{\sqrt2}+\frac{st}{\sqrt2}\right)
=i s t.
\label{eq:localvac}
\end{align}
Substituting these amplitudes into
$E^X_{00}=U_X^\dagger\ket{00}\bra{00}U_X$ gives
\begin{align}
\bra{00}E^X_{00}\ket{11}
&=\bra{00}U_X^\dagger\ket{00}
\bra{00}U_X\ket{11}\nonumber\\
&=\big(\bra{00}U_X\ket{00}\big)^*
\bra{00}U_X\ket{11}\nonumber\\
&=s(i s t)=i s^2t.
\label{eq:effect}
\end{align} 
Since $R_X\ket{00}=\ket{00}$ and $R_X\ket{11}=e^{2i\theta_X}\ket{11}$,
\[
\bra{00}R_X^\dagger E^X_{00}R_X\ket{11}
=e^{2i\theta_X}\bra{00}E^X_{00}\ket{11}.
\]
For $r>0$, Eq.~\eqref{eq:effect} is nonzero. The two sides of Eq.~\eqref{eq:invariance} can then agree only if $e^{2i\theta_X}=1$. Thus $\theta_X=0$ or $\pi$ modulo $2\pi$. For fixed pump phases, the symmetry of the measurement on the full Fock space under Eq.~\eqref{eq:local_rotation} is therefore $\mathbb Z_{2,A}\times\mathbb Z_{2,B}$. A common rotation of the two-photon input gives only an overall phase.

\textit{Quantum Fisher information.---}The two components in the main text have squared norms $1/2$. In the order $(a,b,c,d)$, the normalized states are
\begin{align*}
\ket{\xi_{\rm o}}_{abcd}&=\sqrt2\ket{\Psi_{\rm o}}
=\tfrac{1}{\sqrt2}(\ket{1001}+i e^{i\phi}\ket{0110}),\\
\ket{\xi_{\rm e}}_{abcd}&=\sqrt2\ket{\Psi_{\rm e}}
=\tfrac{1}{\sqrt2}(i\ket{1010}+e^{i\phi}\ket{0101}).
\end{align*}
For either state $\ket{\xi}$, only the second term depends on $\phi$. Differentiation multiplies that term by $i$. Thus, with $\ket{\dot\xi}=\partial_\phi\ket{\xi}$,
\[
\braket{\dot\xi|\dot\xi}=\tfrac12,\qquad
\braket{\xi|\dot\xi}=\tfrac i2.
\]
Substituting into the pure-state QFI gives
\begin{align*}
F_Q(\ket{\xi})&=4\big(\braket{\dot\xi|\dot\xi}
-|\braket{\xi|\dot\xi}|^2\big)=4\big(\tfrac12-\tfrac14\big)=1.
\end{align*}
The two terms in $\ket{\xi_{\rm o}}$ both have one photon at each telescope and acquire the same phase $e^{i(\theta_A+\theta_B)}$. In $\ket{\xi_{\rm e}}$, the two terms acquire $e^{2i\theta_A}$ and $e^{2i\theta_B}$. The coherence between them therefore acquires $e^{2i(\theta_A-\theta_B)}$, whose average over independent local phases vanishes. The even sector then becomes
\[
\tfrac12\big(\ket{1010}\bra{1010}+\ket{0101}\bra{0101}\big).
\]
This state is independent of $\phi$ and has zero QFI. For the parity average in Eq.~\eqref{eq:parity_average}, the factor is unity, so both sectors retain unit QFI.

The two sectors are orthogonal. Their weights are both $1/2$ and carry no information about $\phi$. We therefore add the two QFIs with these weights,
\begin{align}
F_Q(\bar\rho)=\frac12,\quad F_Q(\bar\rho_{\rm par})=1.
\label{eq:qfis}
\end{align}
By Eq.~\eqref{eq:invariance}, averaging over rotations that leave the measurement invariant leaves every count probability unchanged. The QFI of the averaged state therefore bounds the CFI of those counts. The passive setup attains its bound of $1/2$. For the setup with squeezing, the bound is $1$. We next calculate the CFI attained with squeezing.

\subsection*{Classical Fisher information from photon counts}
\label{app:counts}

\textit{Input state.---}For one stellar photon, we expand the product of Eqs.~\eqref{eq:star} and~\eqref{eq:inputs} in the order $(a,b,c,d)$,
\begin{align}
\ket{\Psi(\phi)}
&=\ket{\psi_\star(\phi)}\ket{\psi_{\rm SSP}}\nonumber\\
&=\frac{\ket{10}_{ab}+e^{i\phi}\ket{01}_{ab}}{\sqrt2}\otimes
\frac{i\ket{10}_{cd}+\ket{01}_{cd}}{\sqrt2}\nonumber\\
&=\tfrac12\big(i\ket{1010}+\ket{1001}\nonumber\\
&\qquad+i e^{i\phi}\ket{0110}+e^{i\phi}\ket{0101}\big).
\label{eq:cfi_input}
\end{align}
For example, $\ket{10}_{ab}\ket{01}_{cd}=\ket{1001}$ describes a stellar photon at $A$ and the auxiliary photon at $B$. In $\ket{0110}$ their roles are reversed. In $\ket{1010}$ both photons arrive at $A$, and in $\ket{0101}$ both arrive at $B$.

\textit{Local beam splitters.---}For the two modes $(j,k)$ at either telescope, we use the balanced beam splitter transformation
\begin{align*}
a_j^\dagger&\longmapsto(i a_j^\dagger+a_k^\dagger)/\sqrt2,\\
a_k^\dagger&\longmapsto(a_j^\dagger+i a_k^\dagger)/\sqrt2.
\end{align*}
Applying these creation operators to $\ket{00}$ gives
\begin{align*}
\ket{10}&\longmapsto(i\ket{10}+\ket{01})/\sqrt2,\\
\ket{01}&\longmapsto(\ket{10}+i\ket{01})/\sqrt2.
\end{align*}
When both photons arrive at the same telescope, one enters each input port. The terms proportional to $a_j^\dagger a_k^\dagger$ cancel,
\begin{align*}
\ket{11}&\longmapsto
\tfrac12(i a_j^\dagger+a_k^\dagger)(a_j^\dagger+i a_k^\dagger)\ket{00}\\
&=\tfrac{i}{2}\big[(a_j^\dagger)^2+(a_k^\dagger)^2\big]\ket{00}\\
&=\tfrac{i}{\sqrt2}(\ket{20}+\ket{02}).
\end{align*}

We now apply $\mathcal B_A\otimes\mathcal B_B$ to Eq.~\eqref{eq:cfi_input}. For example, the term $\ket{1001}=\ket{10}_A\ket{01}_B$ transforms as
\begin{align*}
\ket{1001}
&\longmapsto \tfrac12(i\ket{10}+\ket{01})_A
                  (\ket{10}+i\ket{01})_B\\
&=\tfrac12\big(i\ket{1100}-\ket{1001}+\ket{0110}+i\ket{0011}\big).
\end{align*}
Similarly, $\ket{0110}=\ket{01}_A\ket{10}_B$ gives
\[
\tfrac12\big(i\ket{1100}+\ket{1001}-\ket{0110}+i\ket{0011}\big).
\]
Both terms give amplitude $i/2$ for $\ket{1100}$. With the coefficients in Eq.~\eqref{eq:cfi_input}, their sum is
\[
\frac12\left(\frac{i}{2}\right)+\frac{i e^{i\phi}}{2}\left(\frac{i}{2}\right)
=\frac{i-e^{i\phi}}{4}.
\]
Collecting the four coincidence terms gives
\begin{align}
\ket{\psi_{\rm o}}
={}&\frac{i-e^{i\phi}}{4}(\ket{1100}+\ket{0011})\nonumber\\
&+\frac{i e^{i\phi}-1}{4}(\ket{1001}-\ket{0110}).
\label{eq:cfi_coinc}
\end{align}
For both photons at the same telescope, we have
\begin{align*}
\ket{1010}&\longmapsto i(\ket{2000}+\ket{0020})/\sqrt2,\\
\ket{0101}&\longmapsto i(\ket{0200}+\ket{0002})/\sqrt2 .
\end{align*}
Their coefficients in Eq.~\eqref{eq:cfi_input} are $i/2$ and $e^{i\phi}/2$. Multiplying by these coefficients gives Eq.~\eqref{eq:same} in the four-mode notation,
\begin{align}
\ket{\psi_{\rm e}}
=\frac{1}{2\sqrt2}\Big[&-(\ket{2000}+\ket{0020})+i e^{i\phi}(\ket{0200}+\ket{0002})\Big].
\label{eq:cfi_bunch}
\end{align}

\textit{Output state and CFI.---}The state after the beam splitters is $\ket{\Psi_{\rm BS}}=\ket{\psi_{\rm o}}+\ket{\psi_{\rm e}}$. Each output mode now passes through an identical squeezer $S=S(r,0)$. Thus Eq.~\eqref{eq:cfi_out} becomes
\[
\ket{\Psi_{\rm out}(\phi)}=S^{\otimes4}
\big(\ket{\psi_{\rm o}}+\ket{\psi_{\rm e}}\big).
\]
Suppose a term $\ket{\mathbf p}=\ket{p_a,p_b,p_c,p_d}$ has coefficient $C_{\mathbf p}(\phi)$ in $\ket{\Psi_{\rm BS}}$. The amplitude to detect $n_j$ photons in mode $j$ from $p_j$ incident photons is $\bra{n_j}S\ket{p_j}$. Multiplying the four single-mode amplitudes and summing over the eight terms in Eqs.~\eqref{eq:cfi_coinc} and~\eqref{eq:cfi_bunch} gives
\begin{align}
\mathcal A_{\rec}(\phi)
&=\bra{\rec}S^{\otimes4}\ket{\Psi_{\rm BS}}\nonumber\\
&=\sum_{\mathbf p}C_{\mathbf p}(\phi)
\prod_{j=a,b,c,d}\bra{n_j}S\ket{p_j}.
\label{eq:sum_amp}
\end{align}
The probability is $P^{(1)}_{\rec}=|\mathcal A_{\rec}|^2$. For each outcome of nonzero probability, we square the derivative and divide by the probability. Summing these contributions gives the CFI per received stellar photon,
\begin{equation}
F^{(1)}_{\rec}(\phi)=
\frac{[\partial_\phi P^{(1)}_{\rec}(\phi)]^2}{P^{(1)}_{\rec}(\phi)},
\qquad F_\phi^{(1)}=\sum_{\rec}F^{(1)}_{\rec}(\phi).
\label{eq:cfi_each}
\end{equation}

\textit{Vacuum outcome.---}Consider $\rec=\mathbf 0=(0,0,0,0)$. Here $\mathbf 0$ refers to the four detector counts. The input still contains one stellar and one auxiliary photon. Each term in Eq.~\eqref{eq:cfi_coinc} has two modes with odd photon numbers. Since $S$ preserves parity in each mode, only the four bunched states in Eq.~\eqref{eq:cfi_bunch} contribute. For example,
\begin{align*}
\bra{0000}S^{\otimes4}\ket{2000}
&=\bra{0}S\ket{2}\big(\bra{0}S\ket{0}\big)^3=\frac{\sqrt{s}\,t}{\sqrt2}(\sqrt{s})^3
=\frac{s^2t}{\sqrt2}.
\end{align*}
The other three bunched states give the same amplitude. Adding the four terms with their coefficients gives
\begin{align*}
\mathcal A_{\mathbf 0}(\phi)
&=\frac{s^2t}{\sqrt2}\frac{-2+2i e^{i\phi}}{2\sqrt2}=\tfrac12s^2t(-1+i e^{i\phi}).
\end{align*}
We can also calculate $\mathcal A_{\mathbf 0}$ directly from the two input terms $\ket{1010}$ and $\ket{0101}$. In Eq.~\eqref{eq:localvac}, the amplitude for zero counts is $i s t$ at the telescope receiving both photons and $s$ at the other. Thus
\[
\mathcal A_{\mathbf 0}(\phi)
=\underbrace{\tfrac i2(i s t)s}_{\text{both at }A}
+\underbrace{\tfrac{e^{i\phi}}2 s(i s t)}_{\text{both at }B}.
\]
The two alternatives give the same detector outcome. Using $i e^{i\phi}=-\sin\phi+i\cos\phi$ gives Eq.~\eqref{eq:P0000},
\begin{align*}
P^{(1)}_{\mathbf 0}(\phi)
&=\tfrac14s^4t^2\big|-1+i e^{i\phi}\big|^2\\
&=\tfrac14s^4t^2\big[(1+\sin\phi)^2+\cos^2\phi\big]\\
&=\tfrac12s^4t^2(1+\sin\phi).
\end{align*}
Differentiating gives $\partial_\phi P^{(1)}_{\mathbf 0}=\tfrac12s^4t^2\cos\phi$. At $\phi=0$, both the derivative and the probability equal $s^4t^2/2$. For $r>0$, Eq.~\eqref{eq:cfi_each} thus gives Eq.~\eqref{eq:F0000},
\begin{equation}
F^{(1)}_{\mathbf 0}(0)
=\frac{(s^4t^2/2)^2}{s^4t^2/2}=\tfrac12s^4t^2 .
\label{eq:vacuumcfi}
\end{equation}
Writing $q=t^2=\tanh^2r$ gives $s^2=1-q$. The vacuum contribution is $q(1-q)^2/2$, with derivative $(1-q)(1-3q)/2$ with respect to $q$. Its maximum is $2/27$ at $q=1/3$, corresponding to $r=\arctanh(1/\sqrt3)\simeq0.6585$.

\textit{Coincidence outcomes.---}Only $\ket{1100}$ in Eq.~\eqref{eq:cfi_coinc} can give odd counts in $a,b$ and even counts in $c,d$. The total probability $p(\phi)$ of this pattern is the squared magnitude of the coefficient of $\ket{1100}$ before squeezing,
\[
p(\phi)=\left|\frac{i-e^{i\phi}}4\right|^2
=\frac{1-\sin\phi}{8}.
\]
For any outcome in this group, Eq.~\eqref{eq:sum_amp} gives $P^{(1)}_{\rec}=p(\phi)c_{\rec}$, where $c_{\rec}=|\bra{\rec}S^{\otimes4}\ket{1100}|^2$. The weights $c_{\rec}$ are independent of $\phi$ and sum to one because $S$ is unitary and preserves parity. Hence $\partial_\phi P^{(1)}_{\rec}=c_{\rec}\partial_\phi p$. Summing over the group gives
\begin{equation}
\sum_{\rec}\frac{(c_{\rec}\partial_\phi p)^2}{c_{\rec}p}
=\frac{(\partial_\phi p)^2}{p}\sum_{\rec}c_{\rec}
=\frac{(\partial_\phi p)^2}{p}.
\label{eq:grouping}
\end{equation}
At $\phi=0$, this gives $(-1/8)^2/(1/8)=1/8$. The other three groups have $p(0)=1/8$ and $|\partial_\phi p|_{\phi=0}=1/8$ as well, giving a combined CFI of $4\times1/8=1/2$.

\textit{Single-mode squeezing amplitudes.---}To include every outcome with even counts in all four modes, we need the amplitudes for an empty mode and a mode containing two photons to yield $2k$ photons. Write
\[
S\ket{0}=\sum_{k=0}^\infty v_k\ket{2k},\qquad
v_k=\bra{2k}S\ket{0}.
\]
Here $a$ denotes the annihilation operator of a single mode. To obtain $v_k$, write $S=e^{rK}$ with $K=(a^2-a^{\dagger 2})/2$. From $[a,a^\dagger]=1$ we find $[K,a]=a^\dagger$ and $[K,a^\dagger]=a$. Hence
\begin{align*}
\partial_r(SaS^\dagger)&=S[K,a]S^\dagger=Sa^\dagger S^\dagger,\\
\partial_r^2(SaS^\dagger)&=SaS^\dagger .
\end{align*}
At $r=0$ the operator and its derivative are $a$ and $a^\dagger$. Thus $SaS^\dagger=a\cosh r+a^\dagger\sinh r$. Since $a\ket{0}=0$,
\[
0=Sa\ket{0}=(a\cosh r+a^\dagger\sinh r)S\ket{0}.
\]
After division by $\cosh r$, the coefficient of $\ket{2k+1}$ receives one term from $a\ket{2k+2}$ and one from $t a^\dagger\ket{2k}$. Thus
\begin{align*}
\sqrt{2k+2}\,v_{k+1}+t\sqrt{2k+1}\,v_k&=0,\\
v_{k+1}&=-t\sqrt{\frac{2k+1}{2k+2}}\,v_k .
\end{align*}
Starting with $v_1=-tv_0/\sqrt2$ and iterating, we obtain
\[
v_k=v_0(-t)^k\sqrt{\frac{1\cdot3\cdots(2k-1)}{2\cdot4\cdots(2k)}}
=v_0(-t)^k\frac{\sqrt{(2k)!}}{2^k k!}.
\]
Normalization fixes $v_0$ since
\[
1=\sum_k|v_k|^2
=|v_0|^2\sum_{k\ge0}\binom{2k}{k}\left(\frac q4\right)^k
=\frac{|v_0|^2}{\sqrt{1-q}}.
\]
Thus $v_0=\sqrt{s}$, choosing the sign continuous from $r=0$.

For a two-photon input, differentiation of Eq.~\eqref{eq:Sj} at $\vartheta=0$ gives
\[
\partial_r S\ket{0}
=\tfrac12 S(a^2-a^{\dagger 2})\ket{0}
=-\frac{1}{\sqrt2}S\ket{2}.
\]
Projecting onto $\ket{2k}$ gives $\bra{2k}S\ket{2}=-\sqrt2\,\partial_r v_k$. For $r>0$, differentiating the two factors $\sqrt{s}$ and $(-t)^k$ in $v_k$ yields
\[
\partial_r v_k=v_k\left(-\frac t2+\frac{k s^2}{t}\right),
\]
since $\partial_r s=-st$ and $\partial_r t=s^2$. The required matrix elements are therefore
\begin{align}
\bra{2k}S\ket{0}&=v_k
=\sqrt{s}\,(-t)^k\frac{\sqrt{(2k)!}}{2^k k!},\nonumber\\
\bra{2k}S\ket{2}&=-\sqrt2\,\partial_r v_k\nonumber\\
&=\frac{v_k}{\sqrt2}\left(t-\frac{2ks^2}{t}\right).
\label{eq:coeff}
\end{align}
For $k=0$ these are the two amplitudes used in Eq.~\eqref{eq:localvac}.

\textit{All-even outcomes.---}Write $n_j=2k_j$. Let $m=k_a+k_c$ and $n=k_b+k_d$ be the numbers of pairs detected at $A$ and $B$. For the term $\ket{2000}$, Eq.~\eqref{eq:coeff} gives
\begin{align*}
\bra{\rec}S^{\otimes4}\ket{2000}
&=\bra{2k_a}S\ket{2}\,v_{k_b}v_{k_c}v_{k_d}\\
&=\frac{\prod_j v_{k_j}}{\sqrt2}\left(t-\frac{2k_as^2}{t}\right).
\end{align*}
For $\ket{0020}$ we replace $k_a$ by $k_c$ in the parentheses. The two factors add to
\[
2t-\frac{2(k_a+k_c)s^2}{t}=2h_m,\qquad
h_m=t-\frac{ms^2}{t}.
\]
At $B$ the corresponding sum is $2h_n$. Multiplying by the coefficients in Eq.~\eqref{eq:cfi_bunch} gives
\begin{align}
\mathcal A_{\rec}(\phi)
&=\frac{\prod_jv_{k_j}}{\sqrt2}
\frac{-2h_m+2i e^{i\phi}h_n}{2\sqrt2}\nonumber\\
&=\tfrac12\bigg(\prod_j v_{k_j}\bigg)
\big(-h_m+i e^{i\phi}h_n\big).
\label{eq:amp}
\end{align}
For $m=n=0$, we have $h_0=t$ and $v_0^4=s^2$, recovering the vacuum amplitude.

At fixed $m,n$, only the $\phi$-independent factor $\prod_j v_{k_j}$ depends on how the pairs are distributed between output ports. We can therefore group these outcomes as in Eq.~\eqref{eq:grouping}. At $A$, $k$ of the $m$ pairs can occupy mode $a$ and the remaining $m-k$ pairs mode $c$. The corresponding weight summed over $k$ is
\begin{equation}
w_m=\sum_{k=0}^m|v_k|^2|v_{m-k}|^2.
\label{eq:weights}
\end{equation}
We introduce a variable $z$ to keep track of the number of pairs. In the square of $\sum_k|v_k|^2 z^k$, all products with exponents adding to $m$ contribute to the coefficient of $z^m$. By Eq.~\eqref{eq:weights} this coefficient is $w_m$. The binomial series used to normalize the state gives
\begin{align*}
\sum_{k\ge0}|v_k|^2 z^k&=\frac{s}{\sqrt{1-qz}},\\
\sum_{m\ge0}w_m z^m
&=\bigg(\sum_{k\ge0}|v_k|^2 z^k\bigg)^2\\
&=\frac{1-q}{1-qz}=(1-q)\sum_{m\ge0}q^m z^m .
\end{align*}
Comparing coefficients of $z^m$ gives $w_m=(1-q)q^m$. At $B$ the corresponding weight is $w_n$. Let $p_{mn}(\phi)$ be the probability of an all-even outcome with $m$ pairs at $A$ and $n$ pairs at $B$. Summing $|\mathcal A_{\rec}|^2$ for these outcomes gives
\begin{align}
p_{mn}(\phi)
&=\tfrac14 w_m w_n\big|-h_m+i e^{i\phi}h_n\big|^2\nonumber\\
&=\tfrac14 w_m w_n
\big(h_m^2+h_n^2+2h_mh_n\sin\phi\big).
\label{eq:group}
\end{align}

\begin{samepage}
\textit{Total Fisher information.---}At $\phi=0$, the probability and its phase derivative are
\begin{align*}
p_{mn}(0)&=\tfrac14 w_m w_n(h_m^2+h_n^2),\\
\left.\partial_\phi p_{mn}\right|_{\phi=0}&=\tfrac12 w_m w_n h_m h_n .
\end{align*}
\end{samepage}
Each group with $p_{mn}(0)>0$ thus contributes
\[
\frac{(w_m w_n h_m h_n/2)^2}
{w_m w_n(h_m^2+h_n^2)/4}
=w_m w_n\frac{h_m^2 h_n^2}{h_m^2+h_n^2}.
\]
Adding the four coincidence groups, we find
\begin{equation}
\left.F_\phi^{(1)}\right|_{\phi=0}
=\frac12+\sum_{m,n\ge0}w_m w_n
\frac{h_m^2h_n^2}{h_m^2+h_n^2}.
\label{eq:series}
\end{equation}
The term $m=n=0$ is the vacuum contribution, since $w_0^2h_0^2/2=s^4t^2/2$. Terms with $h_m=h_n=0$ have zero probability at every phase and are omitted. At $r=0$ only the coincidence groups contribute.

For Fig.~\ref{fig:results}(a), we first calculate the CFI for each $(m,n)$ and then add the contributions at fixed total photon number $2(m+n)$. We keep these steps separate because different $(m,n)$ with the same total can have opposite phase derivatives. For example, two detected photons in the all-even group correspond to $(m,n)=(1,0)$ or $(0,1)$. At $q=1/3$, we have $h_1=-h_0=-1/\sqrt3$, $w_0=2/3$ and $w_1=2/9$. Substituting in Eq.~\eqref{eq:group} gives
\[
p_{10}(\phi)=p_{01}(\phi)=\frac{2}{81}(1-\sin\phi).
\]
Each gives $(-2/81)^2/(2/81)=2/81$ at $\phi=0$. Together they contribute $4/81\simeq0.0494$ to Fig.~\ref{fig:results}(a).

Summing Eq.~\eqref{eq:series} for $0\leq m,n\leq64$ at $q=1/3$ gives
\begin{align}
\left.F_\phi^{(1)}\right|_{\phi=0}
&\simeq\underbrace{0.500000}_{\text{coincidences}}
 +\underbrace{0.074074}_{\text{vacuum}}
 +\underbrace{0.147125}_{\text{other all-even}}\nonumber\\
&=0.721199 .
\label{eq:result}
\end{align}
This result is conditioned on one stellar photon. To obtain the CFI per temporal mode, we also include the stellar vacuum. With the shared photon present, the stellar vacuum gives odd total counts, with probabilities independent of $\phi$. One stellar photon gives even total counts, for which $P_{\rec}=\epsilon P_{\rec}^{(1)}$. These include both coincidence and all-even outcomes. Writing $N=\sum_j n_j$, we obtain in the vacuum--one-photon approximation
\begin{align*}
F_\phi
&=\sum_{\rec:\,N\ {\rm even}}
  \frac{(\epsilon\,\partial_\phi P_{\rec}^{(1)})^2}
       {\epsilon P_{\rec}^{(1)}}\\
&=\epsilon F_\phi^{(1)}
\simeq0.7212\,\epsilon
\end{align*}
at $\phi=0$ and $q=1/3$.

\end{document}